\documentclass[journal]{IEEEtran}
\usepackage[T1]{fontenc}
\usepackage{lmodern}
\usepackage{amsmath,amssymb,graphicx,booktabs,siunitx,xcolor}
\usepackage{tikz}
\usetikzlibrary{arrows.meta,positioning}
\usepackage[hidelinks]{hyperref}
\usepackage[capitalise,nameinlink]{cleveref}

\newcommand{\qnsat}{QNSat}

\begin{document}
\title{QNSat: A Discrete-Event Simulator for Satellite Quantum Networks with Orbital Dynamics and a Full Classical Network Stack}
\author{Joan~A.~Ruiz-de-Azua\IEEEauthorrefmark{1}\IEEEauthorrefmark{2},
        Gerard~Garc\'ia\IEEEauthorrefmark{1},
        Antoine~Quetineau\IEEEauthorrefmark{1},
        Roger~M\'endez\IEEEauthorrefmark{1},
        Paula~Mart\'inez\IEEEauthorrefmark{1},
        Umberto~Paganelli\IEEEauthorrefmark{1},
        Anna~Caterina~Gravenhorst\IEEEauthorrefmark{1},
        David~F.~Mar\'in\IEEEauthorrefmark{1},
        and~Pol~G\'alvez\IEEEauthorrefmark{1}\\[2.1ex]
        \small{\IEEEauthorrefmark{1}Department of Network Engineering, Universitat Politècnica de Catalunya-BarcelonaTech (UPC), 08034, Barcelona, Spain\\
        \IEEEauthorrefmark{2}Corresponding author: ja.ruiz.de.azua@upc.edu\\}
}

\maketitle

\begin{abstract}
We present \qnsat{}, a discrete-event simulator for satellite quantum networks built as an extension of DSS-SIM on ns-3. \qnsat{} runs three coupled aspects in a single engine: Kepler-propagated orbital dynamics, which decide when links exist and how the range-dependent channel transmissivity varies; a quantum stack that represents entangled pairs as Werner states, delivers photons with loss-driven per-attempt success from the link budget, applies per-half depolarising or dephasing memory decay, and performs entanglement swapping; and the unmodified ns-3 classical protocol stack, over which the heralding messages travel as ordinary IP packets whose serialization, queueing and propagation delays emerge from the simulated network rather than from an assumed delay parameter. We describe the architecture, a reference scenario in which a \SI{500}{km} low-Earth-orbit satellite swaps entanglement between two ground stations \SI{300}{km} apart, and a validation of the engine against closed-form predictions that use only the geometry and the configuration: per-attempt success and channel loss against the link budget, fidelity bookkeeping against the decay and swap rules with residuals at rounding level over $56.8\times10^6$ swaps, and the entanglement rate of the two-link swapping chain against a memory-inclusive bound derived from Little's law, which extends the satellite-link model of Fittipaldi et al.\ to failure by timeout. All code, run configurations and analysis scripts are publicly available.
\end{abstract}


\section{Introduction}
\label{sec:intro}

\IEEEPARstart{E}{ntanglement} distribution over intercontinental distances is the enabling function of a quantum network~\cite{kimble2008,wehner2018}. Because photon loss in optical fibre grows exponentially with distance, satellites are the natural relay: most of the propagation path is in vacuum, and entangled photons have been distributed between ground stations separated by more than \SI{1200}{km} through two satellite downlinks~\cite{micius}, an unknown quantum state has been teleported from ground to orbit over up to \SI{1400}{km}~\cite{micius_teleport}, and a \SI{23}{kg} microsatellite has demonstrated real-time quantum key distribution to portable ground stations~\cite{jinan1}. Repeat constellations in which satellites carry quantum memories and perform entanglement swapping are the proposed next step~\cite{wallnofer2022}.

Designing and operating such networks requires simulation tools that capture three coupled aspects at once: the orbital dynamics, which decide when links exist, how long they last and how the range-dependent channel transmissivity varies; the quantum physics, which decides whether an attempt delivers a usable entangled pair and how fast stored pairs decohere; and the classical control network, which carries the heralding and coordination messages on which every quantum protocol depends. Existing simulators cover subsets of this space: general-purpose quantum-network simulators~\cite{netsquid,sequence,qunetsim,q2ns} model quantum hardware and protocols in detail but on static terrestrial topologies; satellite-oriented tools~\cite{quasar,qnetsim,wallnofer2022} add orbital dynamics but abstract the classical network to fixed delays; and link-level satellite analyses~\cite{fittipaldi2024} derive entanglement rates analytically without a protocol stack at all.

This paper presents \qnsat{}, a discrete-event simulator for satellite quantum networks built as an extension of DSS-SIM~\cite{dsssim2018}, a satellite-network simulator on ns-3~\cite{ns3}. \qnsat{} runs the three aspects in a single engine: Kepler-propagated orbits and space channels; a quantum stack that represents states explicitly, applies per-attempt delivery probabilities from the link budget, tracks memory decoherence per stored half, and performs swapping and teleportation; and the unmodified ns-3 classical protocol stack, over which heralds travel as ordinary TCP or UDP packets whose serialization, queueing and propagation delays emerge from the simulated network rather than from an assumed delay parameter. The classical network is therefore not an abstraction whose adequacy must be argued: it is part of the model, and its effect can be measured by switching heralding modes while holding the physics fixed.

The contributions of this preprint are: (1) the architecture of \qnsat{} and its public implementation; (2) a reference scenario and configuration; (3) a validation of the engine against closed-form predictions that use only the geometry and the configuration, such as per-attempt success and channel loss against the link budget, fidelity bookkeeping against the decay and swap rules, and the entanglement rate of a two-link swapping chain against a memory-inclusive bound derived from Little's law, which extends the satellite-link model of Fittipaldi et al.~\cite{fittipaldi2024} to failure by timeout. \qnsat{} code is publicly available~\cite{QNSat2026-code}.

The remaining of this work is structured as follows. Section \ref{sec:related} details the works present in the state of the art that are  related to \qnsat{} development. The architecture of \qnsat{} is presented in Section \ref{sec:architecture}. Section \ref{sec:scenario} details the reference scenario that the \qnsat{} is validated. Section \ref{sec:validation} presents and discusses the results of the \qnsat{} validation. Finally, Section \ref{sec:conclusions} concludes the work.

\section{Related Work}
\label{sec:related}

General-purpose quantum-network simulators model the quantum devices and protocols in
detail. NetSquid~\cite{netsquid} is a discrete-event platform with a quantum computing
library that tracks time-dependent quantum states; SeQUeNCe~\cite{sequence} is a
modular discrete-event simulator with hardware, entanglement-management, resource- and
network-management modules; QuNetSim~\cite{qunetsim} is a Python framework focused on
the network layer and protocol prototyping. These tools simulate terrestrial topologies
with static nodes; none of them propagates orbits or models satellite contact windows.

Satellite-specific simulators add the space dimension. QUASAR~\cite{quasar} is a
lightweight simulator of entanglement distribution in LEO constellations, integrating
dynamic orbital topologies, time-varying optical transmittance and memory decoherence
into network-layer attributes. QNETSIM~\cite{qnetsim} is a modular discrete-event
simulator for satellite and hybrid space--ground quantum networks developed in an ESA
project, integrating orbital geometry, free-space and fibre channels, quantum memories
and a software-defined control plane. Both abstract the classical coordination
network to a larger degree than a full network-stack simulation.

ns-3~\cite{ns3} is a network simulation engine that represents networks as a set of nodes and protocol stack, and the interaction of the different components in the simulation follows an event-driven engine. On top of this simulation framework, different extensions have been developed. Regarding quantum modules bringing quantum primitives into a production network simulator, Q2NS~\cite{q2ns} augments ns-3 with quantum nodes, channels and state backends (state-vector, density-matrix and stabilizer), explicitly co-simulating classical
signalling with ns-3's event-driven semantics; its scenarios use fixed topologies and
do not include orbital propagation.

DSS-SIM~\cite{dsssim2018}, the base of \qnsat{}, was built to simulate networks of interacting satellites: it computes orbital trajectories, emulates spacecraft subsystems and payloads, and executes classical protocol stacks (including store-and-forward operation) on ns-3. \qnsat{} adds the quantum stack to this base. We restrict the comparison to these verifiable feature differences and do not compare performance against other simulators.

\section{Architecture}
\label{sec:architecture}

\subsection{Base platform: DSS-SIM}
DSS-SIM~\cite{dsssim2018} is a discrete-event simulator built on ns-3
that simulates networks of heterogeneous satellites. Its components relevant here are: (i) orbital trajectory models (Kepler propagation, with SGP4 support in the satellite-network library), (ii) the \texttt{SpaceChannel} and \texttt{SpaceNetDevice} classes, which extend the ns-3 channel and net-device abstractions with space-link propagation models and contact scheduling between moving nodes, (iii) emulatable spacecraft subsystems and resource models, (iv) the standard ns-3 classical protocol stack (e.g. TCP, UDP, IP) running unmodified on top of the space devices, and (v) persistent event logging to a database which records the essential simulation metrics.

\subsection{Quantum-stack layers}
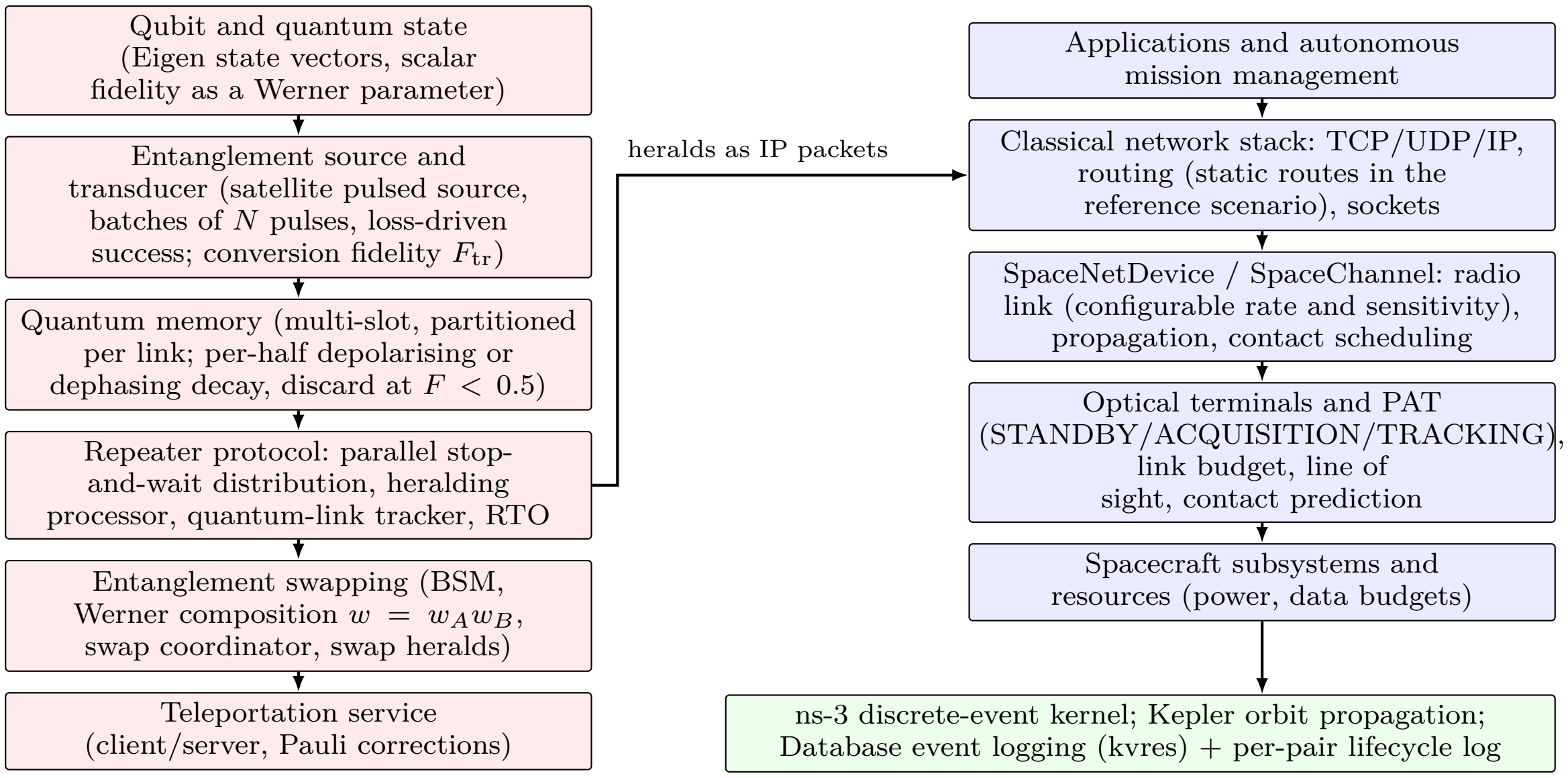
\begin{figure*}[t]
\centering
\begin{tikzpicture}[
  font=\footnotesize,
  box/.style={draw, rounded corners=1pt, align=center, minimum height=5.2mm, inner sep=2.5pt},
  qlayer/.style={box, fill=red!8, text width=56mm},
  dlayer/.style={box, fill=blue!8, text width=56mm},
  base/.style={box, fill=green!8},
  arr/.style={-{Latex[length=1.6mm]}, thick}
]
\node[qlayer] (qubit) at (-1,0) {Qubit and quantum state (Eigen state vectors, scalar fidelity as a Werner parameter)};
\node[qlayer, below=2mm of qubit] (source) {Entanglement source and transducer (satellite pulsed source, batches of $N$ pulses, loss-driven success; conversion fidelity $F_{\mathrm{tr}}$)};
\node[qlayer, below=2mm of source] (memory) {Quantum memory (multi-slot, partitioned per link; per-half depolarising or dephasing decay, discard at $F<0.5$)};
\node[qlayer, below=2mm of memory] (repeater) {Repeater protocol: parallel stop-and-wait distribution, heralding processor, quantum-link tracker, RTO};
\node[qlayer, below=2mm of repeater] (swap) {Entanglement swapping (BSM, Werner composition $w=w_Aw_B$, swap coordinator, swap heralds)};
\node[qlayer, below=2mm of swap] (tele) {Teleportation service (client/server, Pauli corrections)};
\node[dlayer, text width=56mm] (app) at (8.5,0) {Applications and autonomous mission management};
\node[dlayer, below=2mm of app] (net) {Classical network stack: TCP/UDP/IP, routing (static routes in the reference scenario), sockets};
\node[dlayer, below=2mm of net] (dev) {SpaceNetDevice / SpaceChannel: radio link (configurable rate and sensitivity), propagation, contact scheduling};
\node[dlayer, below=2mm of dev] (opt) {Optical terminals and PAT (STANDBY/ACQUISITION/TRACKING), link budget, line of sight, contact prediction};
\node[dlayer, below=2mm of opt] (subsys) {Spacecraft subsystems and resources (power, data budgets)};
\node[base, text width=80mm, below=7.2mm of subsys.south east, anchor=north east] (kernel) {ns-3 discrete-event kernel; Kepler orbit propagation; Database event logging (kvres) + per-pair lifecycle log};
\draw[arr] (repeater.east) -- ++(2.5mm,0) |- node[above, pos=0.7, font=\scriptsize, align=center]{heralds as IP packets} (net.west);
\foreach \a/\b in {qubit/source, source/memory, memory/repeater, repeater/swap, swap/tele}
  \draw[arr] (\a) -- (\b);
\draw[arr] (opt) -- (subsys);
\draw[arr] (dev) -- (opt);
\draw[arr] (net) -- (dev);
\draw[arr] (app) -- (net);
\draw[arr] (subsys.south) -- (subsys.south |- kernel.north);
\end{tikzpicture}
\caption{\qnsat{} architecture. Quantum-stack layers (red, left) are added to the
DSS-SIM/ns-3 base (green kernel, blue right column). Both stacks run on the same
ns-3 discrete-event kernel: orbital dynamics determine when optical and radio
contacts exist, and the heralding messages of the quantum stack traverse the real
classical network stack as IP packets.}
\label{fig:arch}
\end{figure*}

\qnsat{} adds eight layers to this base (Fig.~\ref{fig:arch}); we summarize what each layer models.

\subsubsection{Qubits and quantum states}
A qubit is a quantum particle that can be stored in a quantum memory or propagated
through space. Its state is a standalone or entangled $n$-dimensional state vector
stored as an Eigen complex vector~\cite{eigen}, with Bell-pair types for the two-qubit
entangled case. Entangled pairs are tracked as Werner states with parameter
$w=(4F-1)/3$; each state carries a scalar fidelity that is updated as the particle
ages. No-cloning is enforced structurally: a particle object cannot be duplicated.

\subsubsection{Optical terminals and pointing, acquisition and tracking}
Optical terminals are optical net devices attached to nodes, with a transmit or
receive role and a wavelength; each terminal runs a pointing state machine, depending on the its pointing status. Specifically, a Pointing, Acquisition and Tracking (PAT) system can be abstracted in three different states: (1) \textit{standby}, when the PAT is not connected or pointing towards a target; (2) \textit{acquisition}, when the PAT is acquiring the link; and (3) \textit{tracking}, when the PAT is already connected and is tracking the relative movement. In this model, acquisition takes a configurable mean and variance time model per terminal. While tracking, a pointing error is sampled per terminal and enters the link budget.

\subsubsection{Link budget, line of sight and contact prediction}
For every pair of terminals, the contact model evaluates, at each attempt,
geometrical, atmospheric, pointing and terminal-efficiency losses and combines them
into a per-pulse transmissivity $\eta(t)$, which feeds the source model of
\cref{eq:p}. A link exists when there is line of sight and the received metric meets
the receiver sensitivity: line of sight is checked by a shared, symmetric test (false
for ground--ground pairs; for ground--space pairs, ground elevation at or above a
configurable mask, \ang{10} in the reference scenario; for space--space pairs, the
connecting segment must stay above a minimum grazing altitude). A future-contact
predictor scans the geometry ahead and raises contact-start and contact-end events
that trigger the distribution layer.

\subsubsection{Entanglement source and transducer}
Entanglement distributions is triggered from an entanglement source. This is modeled in \qnsat{} as a component in a node (satellite or ground) that emits photons and they are loss-driven delivered. Specifically, the source emits batches of $N$ pulses at rate $R$,
and an attempt succeeds with probability $p(t)$
(\cref{eq:p}). A successful
delivery creates a Bell pair with initial fidelity $F_0$ (0.97 in the reference
scenario), set on the shared state at delivery. At the receiver, the transducer
models the probabilistic conversion of the flying qubit into a stored (matter) qubit
\cite{rfc9340} with a configurable conversion fidelity $F_{\mathrm{tr}}$ ($1$ in all
runs reported here, i.e. identity).

\subsubsection{Quantum memory}
Quantum memories hold a configurable number of slots (each slot stores one qubit),
partitioned per link in the reference scenario. A stored half decays according to a
selectable model: the exponential-in-fidelity
$F(t)=F_0e^{-t/T}$, a depolarising channel (Werner parameter $w$ multiplied by
$e^{-t/T}$, matching the bookkeeping of \cref{eq:predict}), or a dephasing model. The
factors of the two halves of a pair multiply, and a photon in flight does not decay.
A pair whose fidelity falls below a configurable discard threshold (0.5 here) is
discarded, after a hold time derived from the same decay model. Retrieval and storage
are ideal (unit efficiency) in the runs reported here. Memories announce removal
events to the heralding subsystem and the link tracker.

\subsubsection{Stop-and-wait distribution and heralding over the radio network}
The distribution layer coordinates the lifecycle of each elementary link: it runs
parallel stop-and-wait protocols, one per satellite memory slot of the link, emits
attempts while the contact is open, and detects a failed attempt by a retransmission
timeout, \cref{eq:timeout}. Every node keeps a quantum-link tracker, a local log of
its quantum links mirroring the remote side. The heralding processor propagates
link-state changes between nodes (success, discard and swap heralds) in one of two
modes: abstracted to the one-way light time, reproducing the common analytical
abstraction of the classical channel; or as ordinary IP packets over the simulated
radio network, as persistent TCP connections with Nagle's algorithm disabled,
duplicate suppression at the receiver and static routes --- no shortcut is taken
around the network stack. An option can also inject an extra one-way signalling delay
into every herald, so the sensitivity of a protocol to classical-latency assumptions
can be measured with the physics held fixed.

\subsubsection{Entanglement swapping}
At the repeater node, the swapping coordinator performs Bell-state measurements by
matrix algebra, computes the resulting entangled state and its fidelity, and notifies
the end nodes of the swap outcome through swap heralds over the classical channel. A
swap of pairs with Werner parameters $w_A$ and $w_B$ produces $w=w_Aw_B$
(\cref{sec:validation}); swaps below a configurable fidelity threshold are refused.

\subsubsection{Teleportation}
A teleportation application (client and server) uses a distributed entangled pair,
sends the Bell-measurement outcome over TCP, applies the corresponding Pauli
correction at the receiver, and consumes the entanglement resource.

\subsubsection{Logging}
All layers record their events (contacts, qubit deliveries, stores and removals,
swaps, teleportations, network devices) as timestamped JSON rows in a database
table. In addition, a per-pair lifecycle log records, for every
entangled pair, the timestamps of its birth, storage, swap and delivery together
with the fidelity computed by the engine; this log is the data source for the
validation of \cref{sec:validation}.


\section{Reference Scenario and Configuration}
\label{sec:scenario}

All results in this paper use one reference scenario: a single Low Earth Orbit (LEO) satellite that acts as an entanglement-swapping repeater between two ground stations. This section describes the geometry, the configuration of the quantum and classical layers, and the runs.

\subsection{Geometry}
\begin{figure*}[t]
\centering
\includegraphics[width=\textwidth]{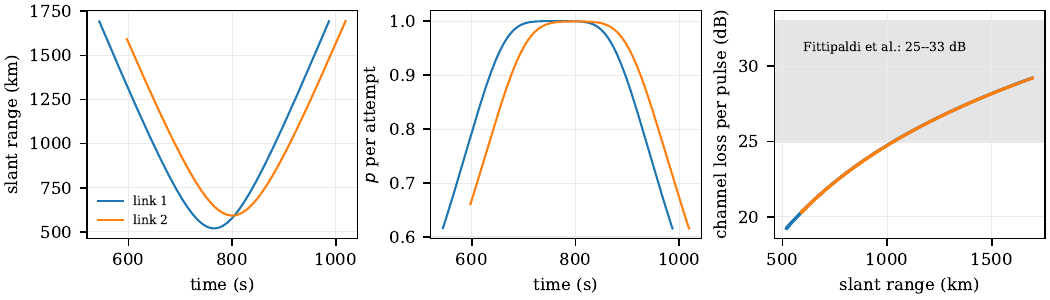}
\caption{Reference pass. Left: slant range of each link. Centre: success probability of one attempt (a batch of $N=1000$ pulses). Right: per-pulse channel loss along the pass, derived from the success probability, against slant range; the shaded band is the downlink attenuation range reported by Fittipaldi et al.~\cite{fittipaldi2024}.}
\label{fig:geometry}
\end{figure*}

The satellite flies in a circular orbit at \SI{500}{km}. The two ground stations are in Barcelona and Valencia, about \SI{300}{km} apart, and each sees the satellite above a \ang{10} elevation mask. The satellite therefore holds two optical links, one to each station (link~1 and link~2), whose visibility windows overlap only partly. \Cref{fig:geometry} shows the pass used for the per-second analysis. Link~1 is in view from \SI{544}{s} to \SI{987}{s} of simulation time and link~2 from \SI{597}{s} to \SI{1019}{s}, so both are in view for \SI{391}{s}. The slant range falls from about \SI{1693}{km} at the mask to \SI{519}{km} (link~1) and \SI{592}{km} (link~2) at closest approach; the one-way light time is therefore between \SI{1.7}{ms} and \SI{5.65}{ms}.

\subsection{Entanglement generation}
The entangled-photon source is on the satellite, and one photon of each pair is sent down to a ground station. The source emits one batch of $N=1000$ pulses every $\tau=\SI{100}{\micro s}$, i.e.\ at most $R=10^4$ attempts per second per link. An attempt succeeds if at least one pulse of the batch is detected, so
\begin{equation}
p(t)=1-\bigl(1-\eta(t)\,\eta_{\mathrm{det}}\bigr)^{N},
\label{eq:p}
\end{equation}
where $\eta(t)$ is the per-pulse transmissivity given by the link budget and $\eta_{\mathrm{det}}$ is the detector efficiency ($\eta_{\mathrm{det}}=0.8$ for this scenario). Along the pass the per-pulse loss is \SIrange{19}{29}{dB}, and $p$ ranges from 0.62 at the mask to almost 1 near zenith (\cref{fig:geometry}). Because $N$ is large, $p$ is close to 1 for most of the pass even though each pulse is strongly attenuated.

\subsection{Memories and fidelity}
Memories are partitioned per link and fixed in size: 200 slots on the satellite (100 per link) and 100 slots per ground station, except where \cref{tab:runs} states otherwise. Each newly stored pair has fidelity $F_0=0.97$ with respect to the target Bell state. States are tracked as Werner states with parameter $w=(4F-1)/3$, and memories are modelled as depolarising channels with coherence time $T$, applied to each stored half separately. A half stored for a time $s$ multiplies $w$ by $e^{-s/T}$, and the factors of the two halves of a pair multiply; a photon in flight does not decay. This per-half rule replaces the single exponential $F_0e^{-t/T}$ model. A pair whose fidelity falls below 0.5 is discarded. A swap of pairs with parameters $w_A$ and $w_B$ produces a pair with $w=w_Aw_B$, i.e.\ $F=F_AF_B+(1-F_A)(1-F_B)/3$, and the result keeps decaying in both ground memories until it is delivered.

\subsection{Distribution protocol and heralding}
Each link runs a parallel stop-and-wait protocol: every satellite slot of the link hosts one attempt at a time. A ground station that detects a photon and stores it sends a success herald to the satellite. A failed attempt is not reported; the satellite detects it when the timeout
\begin{equation}
\tau_{\mathrm{to}}=1.5\cdot2\,\bigl(d_{\max}+t_{\mathrm{tx}}\bigr)
\label{eq:timeout}
\end{equation}
expires, where $d_{\max}=\SI{5.65}{ms}$ is the largest one-way light time at the elevation mask and $t_{\mathrm{tx}}$ is the transmission time of one herald. This is the shortest timeout that never expires before the herald of a successful attempt on an idle link. A herald carries \SI{26}{B} of payload and occupies \SI{92}{B} on air with its TCP/IP headers. The satellite swaps continuously: as soon as it holds a heralded pair on each link it swaps the oldest ones and sends a swap herald to each ground station. An end-to-end pair is counted as delivered when the later of the two swap heralds arrives, after which a consumer application releases its memory slots.

Heralds are carried in one of two ways:
\begin{itemize}
\item \emph{Light-time heralding.} Each herald arrives after the propagation delay, without simulating the radio link. Attempts are still restricted to the visibility windows, and the timeout of \cref{eq:timeout} is \SI{16.96}{ms}. This reproduces the common analytical abstraction of the classical channel.
\item \emph{Simulated radio link.} Heralds travel over the DSS-SIM network stack on a radio link of fixed rate: one persistent TCP connection per contact with Nagle's algorithm disabled, store-and-forward above TCP, duplicate suppression at the receiver and static routes. The radio channel is error-free and the two ground stations are not connected to each other. The timeout is \SI{16.96}{ms} at \SI{1}{Gbit/s}, \SI{19.2}{ms} at \SI{1}{Mbit/s} and \SI{247}{ms} at \SI{9.6}{kbit/s}.
\end{itemize}
Retrieval and Bell-state measurements are ideal (unit efficiency) in all runs reported here.

\begin{table}[t]
\centering
\caption{Reference configuration.}
\label{tab:config}
\footnotesize
\begin{tabular}{@{}lp{5.4cm}@{}}
\toprule
Parameter & Value \\
\midrule
Orbit & circular, \SI{500}{km} \\
Ground stations & Barcelona, Valencia (\SI{\approx300}{km} apart); \ang{10} mask \\
Source & batches of $N=1000$ pulses every \SI{100}{\micro s} ($R=10^4$ s$^{-1}$) \\
Detector efficiency & 0.8 \\
Initial fidelity $F_0$ & 0.97 \\
Memory slots & satellite 200 (100 per link); ground 100 (170 in two runs) \\
Decay & depolarising, per stored half, coherence time $T$ \\
Discard threshold & $F<0.5$ \\
Distribution & parallel stop-and-wait; failure detected by timeout, \cref{eq:timeout} \\
Herald & \SI{26}{B} payload, \SI{92}{B} on air, TCP \\
Heralding & light-time, or radio link at \SI{1}{Gbit/s}, \SI{1}{Mbit/s}, \SI{9.6}{kbit/s} \\
Swapping & continuous, oldest pairs first; ideal Bell-state measurement \\
\bottomrule
\end{tabular}
\end{table}

\subsection{Runs}
\Cref{tab:runs} lists the runs. The \emph{daily runs} simulate \SI{24}{h} and log the timestamps of every pair (birth, storage, swap and delivery) together with the fidelity computed by the engine. The \emph{single-pass runs} log, for each second and each link, the slant range, $p$, the number of attempts, the number of heralded pairs and the mean slot occupancy per attempt. All runs use one seed: the checks below are either deterministic pair by pair or average $10^5$--$10^7$ attempts.

\begin{table*}[t]
\centering
\caption{Runs. All use the reference scenario, ideal retrieval and swapping, and seed~1.}
\label{tab:runs}
\small
\begin{tabular}{@{}lllll@{}}
\toprule
Set & Heralding & $T$ (s) & Ground slots & Duration \\
\midrule
Daily & light-time; radio \SI{1}{Mbit/s} & 1, 1.5, 2.5, 5, 10 & 100 & \SI{24}{h} \\
Single pass & light-time; radio \SI{1}{Gbit/s} & 10 & 170 & one pass \\
Single pass & radio \SI{1}{Mbit/s}; radio \SI{9.6}{kbit/s} & $10^6$ & 100 & one pass \\
\bottomrule
\end{tabular}
\end{table*}

\section{Validation Results}
\label{sec:validation}

We validate the engine against closed-form predictions that use only the configuration and the geometry, never quantities measured in the same run. \Cref{tab:summary} summarises the checks.

\begin{table*}[t]
\centering
\caption{Summary of the validation checks.}
\label{tab:summary}
\small
\begin{tabular}{@{}p{4.2cm}p{6.6cm}p{5.4cm}@{}}
\toprule
Check & Prediction & Result \\
\midrule
Fidelity bookkeeping & Per-half decay and swap rule from logged times & max.\ error $3.7\times10^{-11}$ over $56.8\times10^6$ swaps \\
Rate, both links in view & $\min\{Rp,\,Mp/\tau_{\mathrm{hold}}\}$ of the weaker link & 0.992 of the bound \\
Rate, one link in view & One batch of 100 per discard time, \SI{5.29}{s} & batches every \SI{\approx5.3}{s} \\
Radio link at \SI{1}{Gbit/s} & Same as light-time heralding & $+177$ of $6.66\times10^6$ ($3\times10^{-5}$) \\
\bottomrule
\end{tabular}
\end{table*}

\subsection{Fidelity bookkeeping}
\begin{figure}[t]
\centering
\includegraphics[width=\columnwidth]{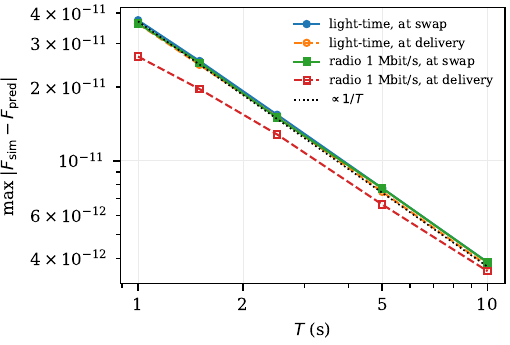}
\caption{Largest absolute difference between the fidelity computed by the engine and \cref{eq:predict}, per daily run, at the swap and at delivery.}
\label{fig:residual}
\end{figure}

For each swap in the daily runs we recompute the fidelity from the logged timestamps alone. With $t^{\mathrm{sat}}_X$ and $t^{\mathrm{gnd}}_X$ the times at which the two halves of elementary pair $X$ were stored, $t_{\mathrm{sw}}$ the swap time and $t_{\mathrm{del}}$ the delivery time,
\begin{equation}
\begin{aligned}
w_X&=w_0\,e^{-[(t_{\mathrm{sw}}-t^{\mathrm{sat}}_X)+(t_{\mathrm{sw}}-t^{\mathrm{gnd}}_X)]/T},\\
w_{\mathrm{sw}}&=w_Aw_B,\qquad
w_{\mathrm{del}}=w_{\mathrm{sw}}\,e^{-2(t_{\mathrm{del}}-t_{\mathrm{sw}})/T},
\end{aligned}
\label{eq:predict}
\end{equation}
with $w_0=(4F_0-1)/3$ and $F=(1+3w)/4$. \Cref{tab:residuals,fig:residual} compare this prediction with the fidelity computed by the engine. Over the ten runs and $56.8\times10^6$ swaps the largest absolute difference is $3.7\times10^{-11}$, and the median is zero in every run. The largest difference falls as $1/T$, which is the behaviour of rounding error in $e^{-s/T}$; a modelling error would be many orders of magnitude larger and would not scale in this way. No timestamp is missing in any run. The light-time runs refuse 20--30 swaps per day at $T\leq\SI{2.5}{s}$ because one of the inputs has fallen below the 0.5 threshold, and 100--180 pairs per run are still in memory when the run ends; both are excluded from the residuals and counted in the bookkeeping cross-check (swaps plus refused swaps equal the engine's swap counter in every run).

\begin{table*}[t]
\centering
\caption{Daily runs: swaps checked and largest absolute fidelity error.}
\label{tab:residuals}
\small
\begin{tabular}{@{}lrrrrrr@{}}
\toprule
Heralding & $T$ (s) & Swaps & Refused & Delivered & Max.\ error, swap & Max.\ error, delivery \\
\midrule
Radio \SI{1}{Mbit/s} & 1 & 906,195 & 0 & 906,017 & $3.63\times10^{-11}$ & $2.66\times10^{-11}$ \\
 & 1.5 & 906,130 & 0 & 905,948 & $2.51\times10^{-11}$ & $1.96\times10^{-11}$ \\
 & 2.5 & 906,287 & 0 & 906,104 & $1.50\times10^{-11}$ & $1.28\times10^{-11}$ \\
 & 5 & 905,888 & 0 & 905,705 & $7.72\times10^{-12}$ & $6.63\times10^{-12}$ \\
 & 10 & 906,234 & 0 & 906,050 & $3.85\times10^{-12}$ & $3.55\times10^{-12}$ \\
Light-time & 1 & 10,449,917 & 20 & 10,449,820 & $3.74\times10^{-11}$ & $3.62\times10^{-11}$ \\
 & 1.5 & 10,450,109 & 30 & 10,450,007 & $2.55\times10^{-11}$ & $2.46\times10^{-11}$ \\
 & 2.5 & 10,450,187 & 27 & 10,450,084 & $1.54\times10^{-11}$ & $1.51\times10^{-11}$ \\
 & 5 & 10,449,850 & 0 & 10,449,750 & $7.73\times10^{-12}$ & $7.47\times10^{-12}$ \\
 & 10 & 10,449,891 & 0 & 10,449,772 & $3.86\times10^{-12}$ & $3.74\times10^{-12}$ \\
\bottomrule
\end{tabular}
\end{table*}

\subsection{Entanglement rate over one pass}
\paragraph{Analytical bound}
Two quantities limit the number of pairs a link can herald per second. The source supplies at most $R$ attempts per second, each successful with probability $p(t)$. The memory allows at most $M$ simultaneous attempts, each occupying a satellite slot until its outcome is known: for the herald round trip if it succeeds and for the timeout if it fails. With light-time heralding the expected occupancy per attempt is
\begin{equation}
\tau_{\mathrm{hold}}(t)=p(t)\,2d(t)+\bigl(1-p(t)\bigr)\,\tau_{\mathrm{to}},
\label{eq:hold}
\end{equation}
where $d(t)$ is the one-way light time. By Little's law the heralded rate of a link is then bounded by
\begin{equation}
r(t)\leq\min\Bigl\{R\,p(t),\;\frac{M\,p(t)}{\tau_{\mathrm{hold}}(t)}\Bigr\}.
\label{eq:bound}
\end{equation}
The second term extends the memory-limited rate of Fittipaldi et al.~\cite{fittipaldi2024}, who use the light round trip $2d(t)$ as the occupancy, to failures detected by timeout. Because every swap consumes one pair of each link, the rate of the two-link chain is bounded at each instant by the smaller of the two link bounds. All inputs of \cref{eq:p,eq:hold,eq:bound} come from the geometry and the configuration; none is measured in the run.

\begin{figure}[t]
\centering
\includegraphics[width=\columnwidth]{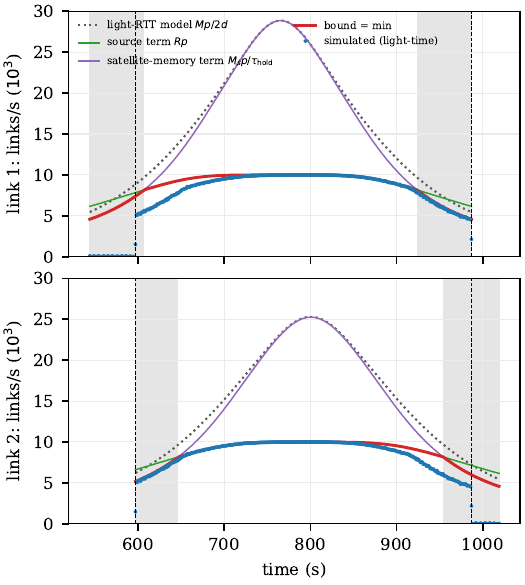}
\caption{Heralded pairs per second over the reference pass with light-time heralding, against the source term and the memory term of \cref{eq:bound}, their minimum, and the light-round-trip model. Shaded: seconds in which the memory term is the smaller. Dashed: both links in view.}
\label{fig:rate}
\end{figure}

\begin{figure}[t]
\centering
\includegraphics[width=\columnwidth]{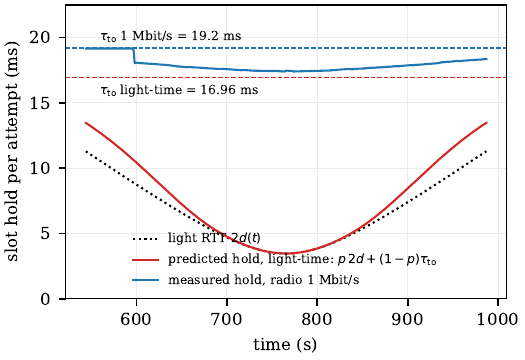}
\caption{Slot occupancy per attempt on link~1: light round trip, prediction of \cref{eq:hold} for light-time heralding, and value measured with a \SI{1}{Mbit/s} radio link (\cref{sec:radio}). Dashed: timeouts.}
\label{fig:hold}
\end{figure}

\paragraph{Both links in view}
\Cref{fig:rate} shows the heralded rate of each link with light-time heralding, together with both terms of \cref{eq:bound} and with the light-round-trip model $Mp/2d$. Near zenith the source term binds: $p\approx1$, so the link heralds about $10^4$ pairs per second, while the light-round-trip model would allow up to $2.9\times$ more. The memory term binds only at low elevation (shaded), where $p$ is lowest and failed attempts hold their slots for the full timeout; there $\tau_{\mathrm{hold}}$ exceeds the light round trip by about 20\% (\cref{fig:hold}). Over the pass the source term binds in 317 of the 444 seconds of link~1 and in 308 of the 423 seconds of link~2.

\begin{figure}[t]
\centering
\includegraphics[width=\columnwidth]{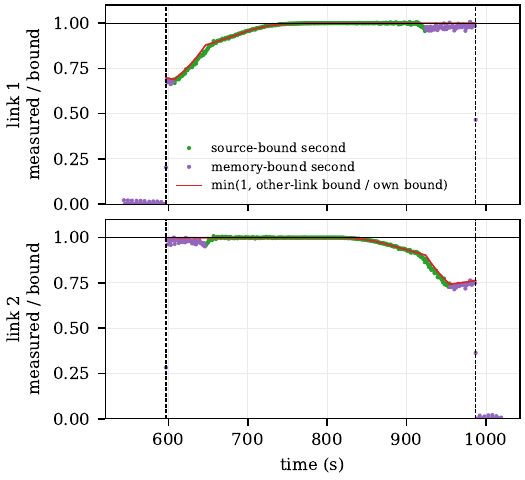}
\caption{Simulated rate divided by the bound of \cref{eq:bound}, per second and per link, coloured by the term that binds. Red: the other link's bound divided by this link's bound, capped at 1.}
\label{fig:ratio}
\end{figure}

\Cref{fig:ratio} divides each simulated rate by its own bound. The two links herald at the same rate in every second (median relative difference $2\times10^{-4}$), because the satellite swaps one pair of each link and a pair that has no partner keeps its slots. The weaker link therefore follows its bound, at 0.999 in the median second (5th--95th percentile 0.966--1.003), and the stronger link is held at the weaker link's rate: its ratio equals the ratio of the two bounds (red line in \cref{fig:ratio}), which drops to 0.67 when link~2 rises and to 0.75 before link~1 sets. Summed over the \SI{391}{s} in which both links are in view, the minimum of the two simulated rates reaches 0.992 of the minimum of the two bounds: 0.999 in the seconds where the source binds and 0.970 where the memory binds (\cref{fig:chain}). The remaining 3\% reflects that \cref{eq:hold} uses the mean occupancy, whereas the occupancy of each attempt is either a round trip or a full timeout. Per link, the simulation reaches 0.948 and 0.952 of the integrated bound while both links are in view (\cref{tab:pass}).

\begin{figure}[t]
\centering
\includegraphics[width=\columnwidth]{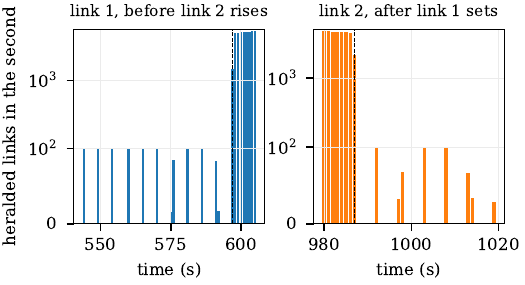}
\caption{Heralded pairs per second when only one link is in view, light-time heralding, $T=\SI{10}{s}$ (logarithmic scale above 100).}
\label{fig:single}
\end{figure}

\paragraph{One link in view}
Before link~2 rises and after link~1 sets, only one link is in view and no swap is possible. \Cref{fig:single} shows that the link in view then heralds one batch of about 100 pairs every \SI{5.3}{s}. A heralded pair keeps its satellite slot until it can be swapped, so the 100 satellite slots of the link fill within a fraction of a second and no further attempt can start. The slots are released when the stored pairs reach the discard threshold. With both halves stored, the fidelity of an unswapped pair is $F(t)=\tfrac14+(F_0-\tfrac14)e^{-2t/T}$, which reaches 0.5 after
\begin{equation}
t_{\mathrm{disc}}=\frac{T}{2}\ln\frac{F_0-1/4}{1/4}=\SI{5.29}{s}\qquad(T=\SI{10}{s},\ F_0=0.97),
\end{equation}
in agreement with the observed interval (batches at 544, 549, 554, 560, 565,\,\dots\,s). The batch size is set by the satellite partition and not by the ground memory, which had 170 slots in this run. As a result, link~1 heralds 1,000 pairs in its first \SI{53}{s} against $0.31\times10^{6}$ allowed by \cref{eq:bound}, and link~2 heralds 529 pairs in its last \SI{32}{s}. Over each whole contact the simulation therefore reaches 0.872 (link~1) and 0.909 (link~2) of the integrated per-link bound, which ignores this coupling.

\begin{table}[t]
\centering
\caption{Single pass with light-time heralding.}
\label{tab:pass}
\footnotesize
\begin{tabular}{@{}lcc@{}}
\toprule
 & Link 1 & Link 2 \\
\midrule
Contact (s) & 544--987 & 597--1019 \\
Heralded pairs & 3,328,706 & 3,328,303 \\
Bound, \cref{eq:bound} & 3,815,720 & 3,662,440 \\
Sim./bound, whole contact & 0.872 & 0.909 \\
Sim./bound, both in view & 0.948 & 0.952 \\
Source-bound seconds & 317 & 308 \\
Light-RTT model / sim. & 2.13 & 1.93 \\
Heralded, one link in view & 1,000 / \SI{53}{s} & 529 / \SI{32}{s} \\
\midrule
Chain, both in view: sim./bound & \multicolumn{2}{c}{0.992} \\
\bottomrule
\end{tabular}
\end{table}

\subsection{Simulated radio link}
\label{sec:radio}
\begin{figure}[t]
\centering
\includegraphics[width=\columnwidth]{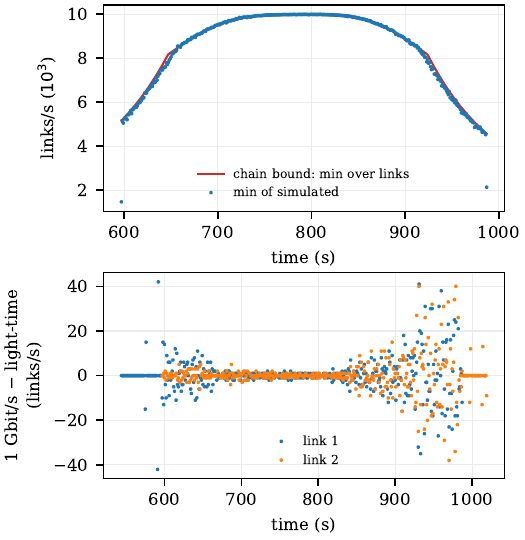}
\caption{Top: bound of the two-link chain (minimum over the links of \cref{eq:bound}) and minimum of the two simulated rates, light-time heralding. Bottom: per-second difference in heralded pairs between a \SI{1}{Gbit/s} radio link and light-time heralding.}
\label{fig:chain}
\end{figure}

\paragraph{\SI{1}{Gbit/s}}
With heralds carried over the simulated network stack on a \SI{1}{Gbit/s} radio link, the pass yields 177 more heralded pairs than with light-time heralding, out of $6.66\times10^6$ ($3\times10^{-5}$); the per-second difference never exceeds 42 pairs and is largest at the edges of the contacts (\cref{fig:chain}). At this rate the network stack adds no measurable delay, and the two heralding modes are equivalent.

\begin{figure}[t]
\centering
\includegraphics[width=\columnwidth]{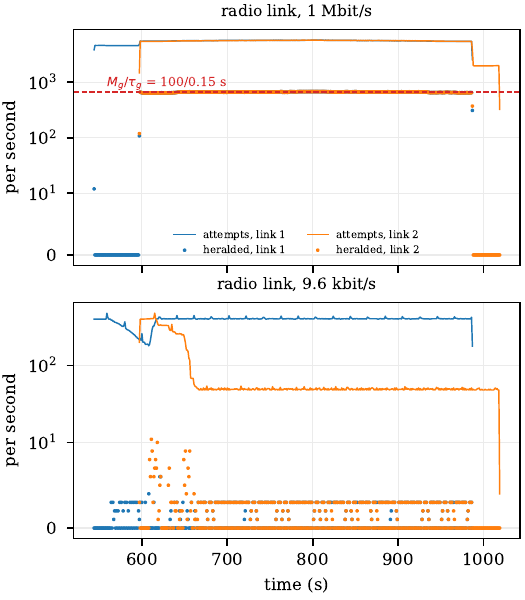}
\caption{Attempts and heralded pairs per second with a \SI{1}{Mbit/s} and a \SI{9.6}{kbit/s} radio link ($T=10^6$\,s). Dashed: 100 ground slots divided by the \SI{150}{ms} occupancy.}
\label{fig:radio}
\end{figure}

\paragraph{\SI{1}{Mbit/s} and \SI{9.6}{kbit/s}}
At lower rates the radio link changes the outcome (\cref{fig:radio}). With a \SI{1}{Mbit/s} link and both stations in view, each link starts about 5,600 attempts per second, each occupying a satellite slot for \SIrange{17.4}{19.2}{ms}, i.e.\ close to the \SI{19.2}{ms} timeout (\cref{fig:hold}); the 100 satellite slots of each link are thus fully used. Only 665 pairs per second are heralded on each link, or 11\% of the attempts, although $p\approx0.91$. Each swap produces two swap heralds of \SI{92}{B} on air, which the satellite sends over its single \SI{1}{Mbit/s} transmitter; this caps the swap rate at $10^6/(2\cdot736)\approx679$ per second. The swap heralds queue for about \SI{145}{ms} at the satellite, so each ground slot stays occupied for about \SI{150}{ms}, and 100 ground slots sustain $100/\SI{0.15}{s}\approx667$ pairs per second. Photons that arrive while the ground memory is full cannot be stored, no success herald is sent, and the satellite releases the slot only at the timeout. Over the pass each link heralds $0.26\times10^6$ pairs, $12.9$ times fewer than with light-time heralding. With a \SI{9.6}{kbit/s} link the timeout is \SI{247}{ms}: link~1 starts about 400 attempts per second, almost all of which time out, while the attempt rate of link~2 falls from 330 to 49 per second after about \SI{660}{s}. The whole pass heralds 516 and 604 pairs on the two links.

\subsection{Channel model}
The per-pulse loss of our link budget along the pass, \SIrange{19}{29}{dB}, is of the same order as, and 4--\SI{6}{dB} lower than, the \SIrange{25}{33}{dB} downlink attenuation reported by Fittipaldi et al.~\cite{fittipaldi2024} for a comparable configuration. Because the rates above are limited by the source and by the memories rather than by channel loss, we compare them with our own bound rather than with the absolute rates of~\cite{fittipaldi2024}. Their correction for a pulse train drifting out of the detection window does not apply to our batch model.

\section{Conclusions}
\label{sec:conclusions}

The deployment of quantum internet requires the integration of satellite systems as enablers for large distance entangled-pairs deployments. Nevertheless, this scenario presents still challenges regarding the protocols that will manage and efficiently achieve this deployment system. To support these novel developments, current simulation engines shall represent not only the quantum mechanics, but also the proper classical channel, which impacts in the end-to-end performance. 

This work presented the \qnsat{}, a simulation engine based on DSS-SIM and ns-3 simulation frameworks. The main difference among the other solutions are the integration of quantum mechanics with protocols operation in the classic region. This enables to understand the impact of both domains, and how they need to coordinate. The architecture of \qnsat{} has been presented, remarking the main models. Its implementation has been validated in a reference scenario of a single LEO satellite, and two ground stations separated by 300 kms. These results demonstrate that \qnsat{} is capable to represent these kind of scenarios, and provide meaningful results towards the design of novel protocols.  

Although current implementation allows already to make this kind of analysis, we state the current limitations, as potential future work to extend the simulator: (1) all results are for a single LEO satellite, and no constellation swapping chain have been simulated; (2) validation runs of \cref{tab:runs} use a single random seed each, and no seed sensitivity is  quantified; (3) ideal retrieval and Bell-state measurement is used; (4)the simulated radio link does not model bit errors or interference; (5) mixed states are not represented, so decoherence is modeled as per-half Werner decay rather than as a channel acting on a density matrix; and (6) the link protocol is a simple baseline, with no multiplexing, scheduling or other link-layer variants.

\bibliographystyle{IEEEtran}
\bibliography{refs}
\end{document}